\documentclass[10pt,twocolumn,secnumarabic,amssymb,nobibnotes,aps,prd,superscriptaddress,floatfix]{revtex4-2}
\usepackage{xcolor,soul}
\sethlcolor{red}
\usepackage{amsmath}
\usepackage{wrapfig}
\usepackage[utf8]{inputenc}  

\usepackage{lipsum}
\usepackage{subfigure}
\usepackage{wrapfig}
\usepackage{xparse,xcoffins}
\usepackage{calligra}
\DeclareMathAlphabet{\mathcalligra}{T1}{calligra}{m}{n}
\DeclareFontShape{T1}{calligra}{m}{n}{<->s*[2.2]callig15}{}

\ExplSyntaxOn
\NewCoffin\imagecoffin
\NewCoffin\labelcoffin

\keys_define:nn { miguel/label }
 {
  label   .tl_set:N = \l_miguel_label_tl,
  labelbox .bool_set:N = \l_miguel_label_box_bool,
  labelbox .default:n = true,
  fontsize .tl_set:N = \l_miguel_label_size_tl,
  fontsize .initial:n = \footnotesize,
  pos .choice:,
  pos/nw .code:n = \tl_set:Nn \l_miguel_label_pos_tl { left,up },
  pos/ne .code:n = \tl_set:Nn \l_miguel_label_pos_tl { right,up },
  pos/sw .code:n = \tl_set:Nn \l_miguel_label_pos_tl { left,down },
  pos/se .code:n = \tl_set:Nn \l_miguel_label_pos_tl { right,down },
  pos/n .code:n = \tl_set:Nn \l_miguel_label_pos_tl { hc,up },
  pos/w .code:n = \tl_set:Nn \l_miguel_label_pos_tl { left,vc },
  pos/s .code:n = \tl_set:Nn \l_miguel_label_pos_tl { hc,down },
  pos/e .code:n = \tl_set:Nn \l_miguel_label_pos_tl { right,vc },
  pos .initial:n = nw,
  unknown .code:n   = \clist_put_right:Nx \l_miguel_label_clist
                       { \l_keys_key_tl = \exp_not:n { #1 } }
 }
\clist_new:N \l_miguel_label_clist
\box_new:N \l_miguel_label_box
\box_new:N \l_miguel_label_image_box

\NewDocumentCommand{\xincludegraphics}{O{}m}
 {
  \group_begin:
  \tl_clear:N \l_miguel_label_tl
  \clist_clear:N \l_miguel_label_clist
  \keys_set:nn { miguel/label } { #1 }
  \tl_if_empty:NTF \l_miguel_label_tl
   {
    \miguel_includegraphics:Vn \l_miguel_label_clist { #2 }
   }
   {
    \SetHorizontalCoffin\imagecoffin
     {
      \miguel_includegraphics:Vn \l_miguel_label_clist { #2 }
     }
    \SetHorizontalCoffin\labelcoffin
     {
      \raisebox{\depth}
       {
        \bool_if:NTF \l_miguel_label_box_bool
         { \fcolorbox{white}{white}{\l_miguel_label_size_tl\l_miguel_label_tl} }
         { \l_miguel_label_size_tl\l_miguel_label_tl }
       }
     }
    \SetVerticalPole\imagecoffin{left}{3pt+\CoffinWidth\labelcoffin/2}
    \SetVerticalPole\imagecoffin{right}{\Width-3pt-\CoffinWidth\labelcoffin/2}
    \SetHorizontalPole\imagecoffin{up}{\Height-3pt-\CoffinHeight\labelcoffin/2}
    \SetHorizontalPole\imagecoffin{down}{3pt+\CoffinHeight\labelcoffin/2}
    \use:x{\JoinCoffins\imagecoffin[\l_miguel_label_pos_tl]\labelcoffin[vc,hc]}
    \TypesetCoffin\imagecoffin
   }
   \group_end:
 }
\NewDocumentCommand{\setlabel}{m}
 {
  \keys_set:nn { miguel/label } { #1 }
 }

\cs_new_protected:Nn \miguel_includegraphics:nn
 {
  \includegraphics[#1]{#2}
 }
\cs_generate_variant:Nn \miguel_includegraphics:nn { V }

\ExplSyntaxOff

\makeatletter
\newcommand{\twocolumncaption}{\@dblarg\@twocolumncaption}
\def\@twocolumncaption[#1]#2{%
  \renewcommand{\@makecaption}[2]{%
    \par\vskip\abovecaptionskip\begingroup\small\rmfamily
    \splittopskip=0pt
    \setbox\@tempboxa=\vbox{
      \@arrayparboxrestore \let \\\@normalcr
      \hsize=.5\hsize \advance\hsize-1em
      \let\\\heading@cr
      \noindent ##1\ ##2\par% this line for aastex
    }%
    \vbadness=10000
    \setbox\z@=\vsplit\@tempboxa to .55\ht\@tempboxa
    \setbox\z@=\vtop{\hrule height 0pt \unvbox\z@}
    \setbox\tw@=\vtop{\hrule height 0pt \unvbox\@tempboxa}
    \noindent\box\z@\hfill\box\tw@\par
    \endgroup\vskip \belowcaptionskip
  }%
  \setlength{\abovecaptionskip}{4ex}%
  \caption[#1]{#2}%
}
\usepackage{graphicx}
\begin{document}

\title{Finite-element analysis of vortex nucleation and lattice formation in
rotating quantum fluids}
\author{Pranav P Pillai}
\email{pranavvvmhss@gmail.com}
\affiliation{Department of Physics, Amrita School of Physical Sciences,
Amrita Vishwa Vidyapeetham, Coimbatore, 641112, India.}
\affiliation{Quantum Complexity and Nonlinear Dynamics Research Laboratory, \\
Amrita School of Engineering, Coimbatore, Amrita Vishwa Vidyapeetham,  India.}

\author{S. Saravana Veni}
\email{s\textunderscore saravanaveni@cb.amrita.edu.in}
\affiliation{Department of Physics, Amrita School of Physical Sciences,
Amrita Vishwa Vidyapeetham, Coimbatore, 641112, India.}
\affiliation{Quantum Complexity and Nonlinear Dynamics Research Laboratory, \\
Amrita School of Engineering, Coimbatore, Amrita Vishwa Vidyapeetham,  India.}

\begin{abstract}

We investigate the dynamical formation of vortex lattice states in rotating
Bose--Einstein condensates confined in a harmonic and rotating anisotropic
trapping potential within the framework of the dissipative
Gross--Pitaevskii equation (GPE). The nonlinear time-dependent equation is solved
numerically using the finite-element method implemented in COMSOL
Multiphysics. {The stationary condensate profile is first
validated through comparison with the Thomas--Fermi approximation, after
which the rotational dynamics and density evolution of the condensate are
analyzed for different rotation frequencies.} The vortex-lattice states are obtained at later times ($t=600$ ms), and the phase profiles confirm the presence of quantized circulation through the appearance of phase singularities and $2\pi$ phase winding around the vortex
cores. {The simulated condensate density exhibits the
characteristic deformation, vortex nucleation, and subsequent development of
ordered vortex-lattice structures observed in rotating Bose--Einstein
condensates, showing good qualitative agreement with experimental density
profiles.} The time evolution of the angular momentum and ellipticity parameter
demonstrates the dynamical connection between collective condensate
deformation and vortex formation. {As the rotation frequency
is increased, vortex nucleation occurs earlier and the condensate develops a
larger vortex population and higher angular momentum. These results
characterize the dynamical pathway from trap-induced condensate deformation
to vortex-lattice formation and provide a finite-element description of the
corresponding experimentally observed density evolution.}

\end{abstract}

\maketitle
%\tableofcontents
\section{Introduction}
Over the past several decades, the study of quantized vortices
\cite{tsubota2002vortex,coddington2003observation,donadello2014observation,wilson2015situ}
in superfluid systems has become a fundamental area of research in
macroscopic quantum physics. Quantized vortices
\cite{fetter2009rotating,fetter2010vortices,patrick2023stability} represent one of the defining
characteristics of superfluidity, where the circulation of the fluid is
quantized and the condensate wave function exhibits a phase singularity
\cite{leanhardt2002imprinting,xing2023structure}. Investigations of these topological
excitations have significantly advanced our understanding of the interplay
between coherence, interactions, and topology in quantum fluids. Early
theoretical studies of quantized vortices were developed in the context of
superfluid helium \cite{donnelly1991quantized}, where the quantization of
circulation was theoretically established
\cite{onsager1949statistical,feynman1955chapter}. The realization of dilute
atomic Bose--Einstein condensates (BECs), however, provided an exceptionally
clean and highly controllable environment for exploring vortex phenomena
under well-defined experimental conditions
\cite{anderson1995observation,davis1995bose}.
{In 1999, quantized vortices were demonstrated in a two-component BEC through
controlled coherent transfer \cite{matthews1999vortices}. Shortly thereafter,
vortices were generated in a condensate by stirring with a focused laser beam
\cite{madison2000vortex}. These developments established dilute atomic BECs as
a platform for investigating vortex formation and dynamics. Rotation
in a BEC \cite{fetter2001vortices,abo2001observation} can be introduced by applying a rotating perturbation or stirring potential to the trapped atomic cloud. As the rotation frequency is
increased, vortex nucleation can occur once the system reaches a characteristic
critical rotational regime. With further increase of the rotation frequency,
additional vortices can enter the condensate and eventually organize into an
ordered vortex lattice \cite{dalfovo1999theory,nilsen2005vortices,white2024triangular,amette2025vortex}. The
critical rotational frequency and the subsequent vortex dynamics depend on
the interaction strength and trapping potential. In
particular, theoretical studies have shown that two- and three-body
interactions can modify the critical frequency and the dynamics of vortex
formation \cite{ghosh2004vortex,mithun2013vortex,deekshita2025synergistic}. Consequently, extensive
theoretical and experimental efforts have been devoted to dynamical vortex states and quantum turbulence \cite{makinen2023rotating,estrada2025many} in rotating BECs.
From a theoretical standpoint, the dynamics of a weakly interacting BEC are
commonly described by the Gross--Pitaevskii equation (GPE), which incorporates
the mean-field interaction within a nonlinear wave equation
\cite{pitaevskii2003bose,pethick2008bose,amette2022turbulence,das2022vortex}. Within this framework, vortices
appear as topological defects of the condensate wave function. For a
condensate described by}
\[
{\psi(\mathbf r)=|\psi(\mathbf r)|e^{iS(\mathbf r)},}
\]
{the corresponding superfluid velocity is given by}
\begin{equation}
{\mathbf{v}_s=\frac{\hbar}{m}\nabla S,}
\end{equation}
{and is irrotational away from vortex cores. The phase singularity at a
vortex core leads to quantized circulation. Thus, for a closed contour $C$
enclosing one or more vortex cores,}
\begin{equation}
{\oint_C\mathbf{v}_s\cdot d\mathbf{l}
=\frac{h}{m}q,}
\end{equation}
where $q$ is an integer winding number. This quantization establishes the
direct connection between the phase structure of the condensate and the
topological character of quantized vortices. A collection of quantized
vortices can, on a coarse-grained scale, produce a velocity field approaching
that of solid-body rotation \cite{fetter2009rotating}. With increasing
rotation frequency, the number of vortices can increase and the vortices may
organize into dense and ordered arrays.
The equilibrium structure of a rotating vortex array is determined by the
minimization of the rotating-frame energy, which reflects the competition
among trapping, interaction, and rotational effects. Tkachenko showed that,
for a rotating superfluid in a cylindrical geometry, the triangular lattice
is energetically favorable among simple vortex-lattice configurations
\cite{tkachenko1966vortex}. Stationary vortex arrays were initially observed
experimentally in rotating superfluid helium
\cite{yarmchuk1979observation}, while recent experiments have provided direct
visualization of their lattice structure, collective oscillations, and
destabilization \cite{peretti2023direct}. The collective dynamics of vortex
lattices also give rise to low-frequency Tkachenko modes, which have been
directly observed in rapidly rotating BECs
\cite{coddington2003observation}. Vortex dynamics in BECs have been investigated in a variety of trapping
geometries, including harmonic \cite{nikolaou2023rotating,nikolaou2024rapidly,liu2023higher,sanjay2025vortex,biswal2026influence}, quartic-quadratic \cite{brito2020breakup}, and toroidal
confinements \cite{stock2005bose,yakimenko2015vortices,sanjay2026toroidal,yakimenko2015vortex}. The choice of confinement modifies
the condensate density profile and therefore influences vortex nucleation,
arrangement, and stability. Harmonic traps, in particular, provide a
well-controlled setting for investigating rotating condensates and the
formation of ordered vortex lattices. Several techniques, including rotating
magnetic traps \cite{ji2008dynamical}, laser stirring \cite{da2023vortex,allen2014isotropic}, and gauge potential \cite{bhat2023vortex,edmonds2020vortex}
trapping potential, have been employed to nucleate vortices in condensates
\cite{silva2022vortex}. These studies demonstrate that vortex formation and
lattice development are governed by the interplay among rotation,
interactions, and external confinement.
Despite the extensive theoretical and experimental literature on rotating Bose--Einstein condensates, finite-element implementations of the dissipative GPE using COMSOL Multiphysics provide an alternative framework for investigating the dynamical pathway of vortex nucleation and lattice formation. In the present work, we investigate the evolution of a rotating two-dimensional condensate using finite-element simulations implemented in COMSOL Multiphysics. {The stationary condensate solution is first benchmarked against the Thomas--Fermi approximation, followed by time-dependent simulations at different rotation frequencies, using the same physical parameters as those employed in the experiment reported in \cite{madison2001stationary}. }Particular emphasis is placed on the evolution of the condensate density and deformation during vortex nucleation and lattice development. The resulting density distributions are compared with experimentally observed rotating condensates, while the corresponding phase distributions confirm the presence of quantized vortices through phase singularities and winding patterns. The temporal evolution of the angular momentum and condensate ellipticity is further analyzed to characterize the relationship between collective condensate deformation, vortex nucleation, and the development of ordered vortex configurations. {In particular, the evolution of the condensate ellipticity during the rotation ramp is examined in comparison with the experimental observations reported in \cite{madison2001stationary}.}
%..........................................................................................
\section{Theoretical Model}
The dynamics of a dilute Bose--Einstein condensate (BEC) at ultracold temperatures is described within the mean-field framework of the GP equation.  {For nonequilibrium condensates, phenomenological damping extensions \cite{choi1998phenomenological} of the GPE are commonly used to account for dissipative coupling and relaxation processes.} Following the approach commonly used to describe vortex nucleation and vortex-lattice formation in rotating BECs
\cite{tsubota2002vortex}, we consider the dissipative GP
equation in the rotating frame \cite{bidasyuk2015stable,tsuzuki2023three,mithun2016disorder},
\begin{eqnarray}
(i - \gamma)\hbar \frac{\partial \psi(\mathbf{r}, t)}{\partial t} &=&\bigg[-\frac{\hbar^2}{2m} \nabla^2+ V(\mathbf{r},t)+ g|\psi(\mathbf{r}, t)|^2- \nonumber \\ &&\Omega L_z - \mu\bigg]\psi(\mathbf{r}, t),
\end{eqnarray}

Here, $\gamma$ is a phenomenological damping parameter, $m$ is the atomic mass, $V(r,t)$ represents external trapping potential. The interaction strength is given by $g = 4\pi\hbar^2 a_s/m$, where $a_s$ is the $s$-wave scattering length. $\Omega$ is the rotation frequency, and
\begin{equation}
L_z = -i\hbar(x\partial_y - y\partial_x)
\end{equation}
is the angular momentum operator along the $z$-axis. We consider an $^{87}Rb$ atom, for which $a_{s}=5.5$nm, $m=1.44\times 10^{-25}$kg, resulting in $g=5.32\times10^{-51}$~J\,m$^3$.
{The phenomenological damping parameter $\gamma$ controls
the rate of dissipative relaxation in the model. Such damping provides a
mechanism through which dynamically excited condensate configurations can
relax toward lower-energy states in the rotating frame, thereby facilitating
the evolution toward an ordered vortex lattices. In the limit $\gamma\rightarrow0$, the corresponding
conservative GP dynamics is recovered. {The damping coefficient $\gamma$ \cite{choi1998phenomenological} is  given by }
\begin{equation}
{\gamma \approx \frac{4m(akT)^2}{\pi \hbar^3} e^{2\mu/kT} \frac{\mu}{kT} K_1 \left( \frac{\mu}{kT} \right) \frac{1}{\bar{\omega}}}
\label{gamma}
\end{equation}
{Here $K_{1}$ is a modified Bessel function and we have assumed equilibrium between the condensate and its surrounding thermal atoms. Using Eq. (\ref{gamma}), we get $\gamma=0.028521$.}
The chemical potential $\mu$ is introduced as the Lagrange multiplier associated with the normalization constraint. The stationary GP equation is solved together with the prescribed atom-number condition}
\begin{equation}
\int |\psi(\mathbf{r},t)|^2  d\mathbf{r} = N.
\end{equation}
{where the two-dimensional condensate density is related to the three-dimensional density through the effective out-of-plane thickness $L$. In the COMSOL implementation, the normalization condition is imposed through a global equation, with $\mu$ treated as the corresponding global unknown. To improve numerical conditioning, the total energy entering the global equation is scaled by the Thomas--Fermi chemical potential ($\mu_{\mathrm{TF}}$), so that the magnitude of the global unknown remains of order unity.}

The external potential consists of a harmonic trapping potential combined with a time-dependent anisotropic contribution that models the effect of a stirring laser field. The harmonic trap is given by
\begin{equation}
V_{\mathrm{trap}} = \frac{1}{2}m\omega_{t}^{2}(x^{2}+y^{2}),
\end{equation}
where {$\omega_t=682.1$Hz is the transverse trapping frequency.} The optical (stirring) potential is written as
\begin{equation}
V_{\mathrm{laser}} = \frac{1}{2}m\omega_{t}^{2}\left(\epsilon_x(t)x^{2}+\epsilon_y(t)y^{2}\right),
\end{equation}
where $\epsilon_x(t)$ and $\epsilon_y(t)$ are time-dependent parameters that introduce an ellipticity in the trap. The total potential is therefore
\begin{equation}
V(x,y,t) = V_{\mathrm{trap}} + V_{\mathrm{laser}}.
\label{total_pot}
\end{equation}

The anisotropic contribution deforms the initially symmetric harmonic trap into an elliptical shape. In the present model, the ellipticity is varied smoothly in time to mimic the experimental ramping of the stirring laser field. Instead of explicitly rotating the potential, the system is described in a rotating frame with angular frequency $\Omega$, where rotation is incorporated through the term $-\Omega L_z$ in the GPE. This formulation is mathematically equivalent to a rotating anisotropic potential.

The effective trap frequencies along the principal axes are given by
\begin{equation}
\omega_X^2 = \omega_t^2(1+\epsilon_x), \qquad
\omega_Y^2 = \omega_t^2(1+\epsilon_y).
\end{equation}
A characteristic transverse frequency $\bar{\omega}$ is defined as
\begin{equation}
\bar{\omega} = \omega_t \sqrt{2+\epsilon_x+\epsilon_y},
\end{equation}
which is used as a reference for the rotation frequency. The rotation frequency is expressed in units of the transverse trapping frequency, such that  $\Omega=\bar{\Omega}\bar{\omega}$, consistently with the convention used in Ref.~\cite{madison2001stationary}. In the experiment, the rotation frequency is expressed as a fraction of this characteristic frequency. However, since the ellipticity parameters are time-dependent, a direct evaluation of $\bar{\omega}$ would introduce an artificial time dependence in $\Omega$. To avoid this, $\bar{\omega}$ is evaluated using fixed reference values of $\epsilon_x=0.03$ and $\epsilon_y=0.09$, ensuring that $\Omega$ remains constant throughout the simulation.
Due to strong confinement along the axial direction, the system is treated as quasi-two-dimensional. The interaction term is therefore modified according to
\begin{equation}
g|\psi|^2 \rightarrow g_{\mathrm{2D}}|\psi|^2,
\qquad
g_{\mathrm{2D}}=\frac{g}{L},
\end{equation}
where $L=0.431 \mu m$ is the effective thickness of the condensate in the axial direction.
In the Thomas--Fermi (TF) regime, where interaction energy dominates over kinetic energy, the condensate density is approximated by
\begin{equation}
n_{\mathrm{TF}}(x,y) =
\frac{\mu - V(x,y)}{g_{\mathrm{2D}}},
\qquad n_{\mathrm{TF}} \ge 0,
\label{appr}
\end{equation}
\begin{figure}
\includegraphics[width=1\linewidth]{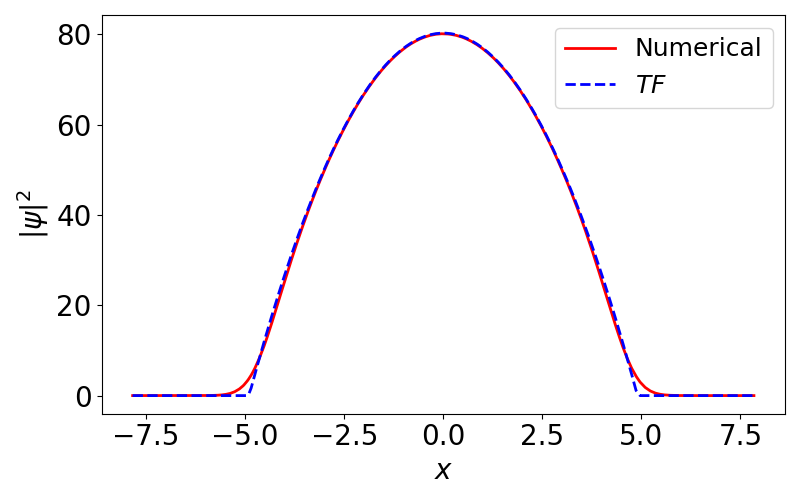}
\caption{
Comparison of the computed condensate density profile (red line) with the Thomas--Fermi approximation (blue line) given by Eq.~(\ref{appr}) along the $x$-direction. The numerical and analytical profiles show good agreement in the central region of the condensate, while deviations appear near the condensate boundary due to kinetic energy effects.
}
\label{TF}
\end{figure}
\begin{figure}[ht]
\includegraphics[width=1.1\linewidth]{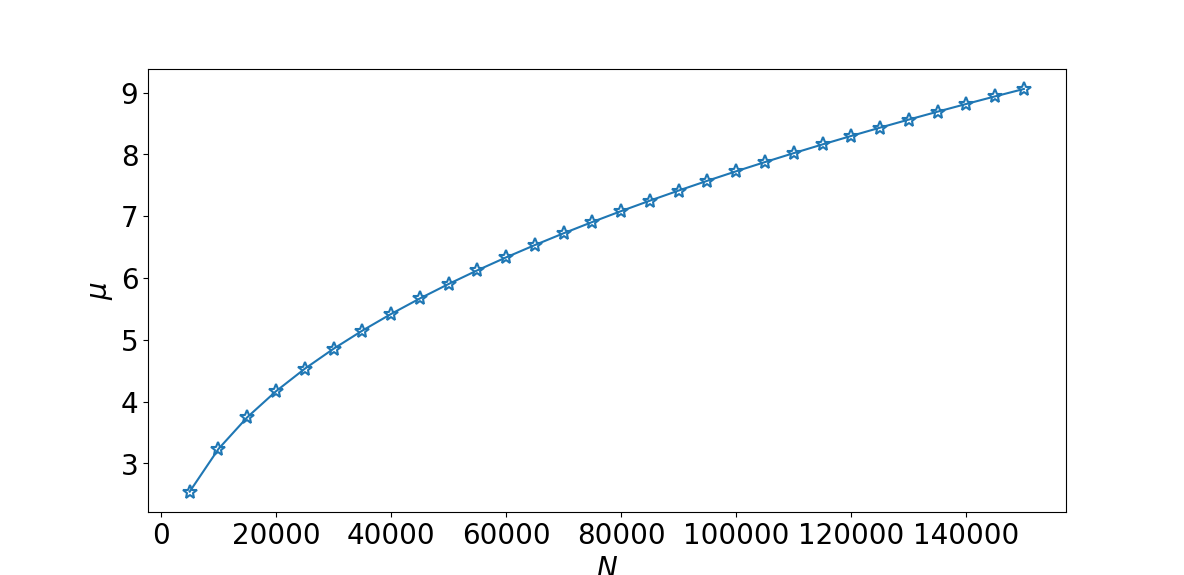}
\caption{{Variation of the dimensionless Thomas--Fermi chemical potential $\mu_{\mathrm{TF}}/\hbar\omega_t$ with condensate atom number $N$. The analytical estimate is used to determine the characteristic condensate parameters prior to the introduction of rotational dynamics.}}
\label{mu_vs_N}
\end{figure}
\begin{figure*}
\centering
\includegraphics[width=0.95\textwidth]{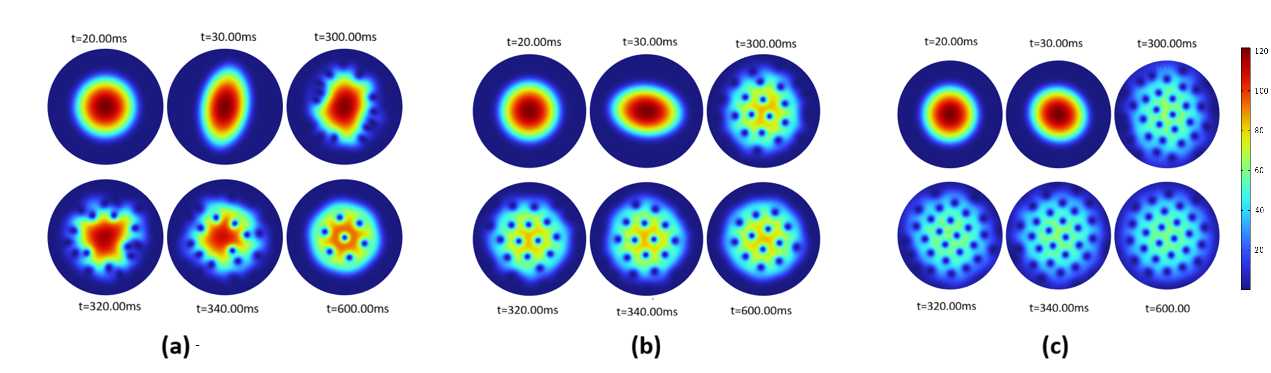}
\caption{Time evolution of the condensate density profile during vortex lattice formation for different rotation frequencies: (a) $\Omega = 0.7\bar{\omega}$, (b) $\Omega = 0.8\bar{\omega}$, and (c) $\Omega = 0.9\bar{\omega}$. The condensate is confined in a combined harmonic and rotating anisotropic optical potential described by Eq.~(\ref{total_pot}) with interaction strength $g = 5.32 \times 10^{-51}\,\mathrm{J\,m^3}$ with $N=1.5 \times 10^{5}$. The vortex population, Nv, increases with the rotation frequency, indicating enhanced vortex nucleation. The corresponding vortex numbers are $N_v = 7$ for $\Omega = 0.7\bar{\omega}$ and $N_v = 13$ for $\Omega = 0.8\bar{\omega}$. }
\label{lat_state}
\end{figure*}
\begin{figure}[t]
\centering
\includegraphics[width=1\linewidth]{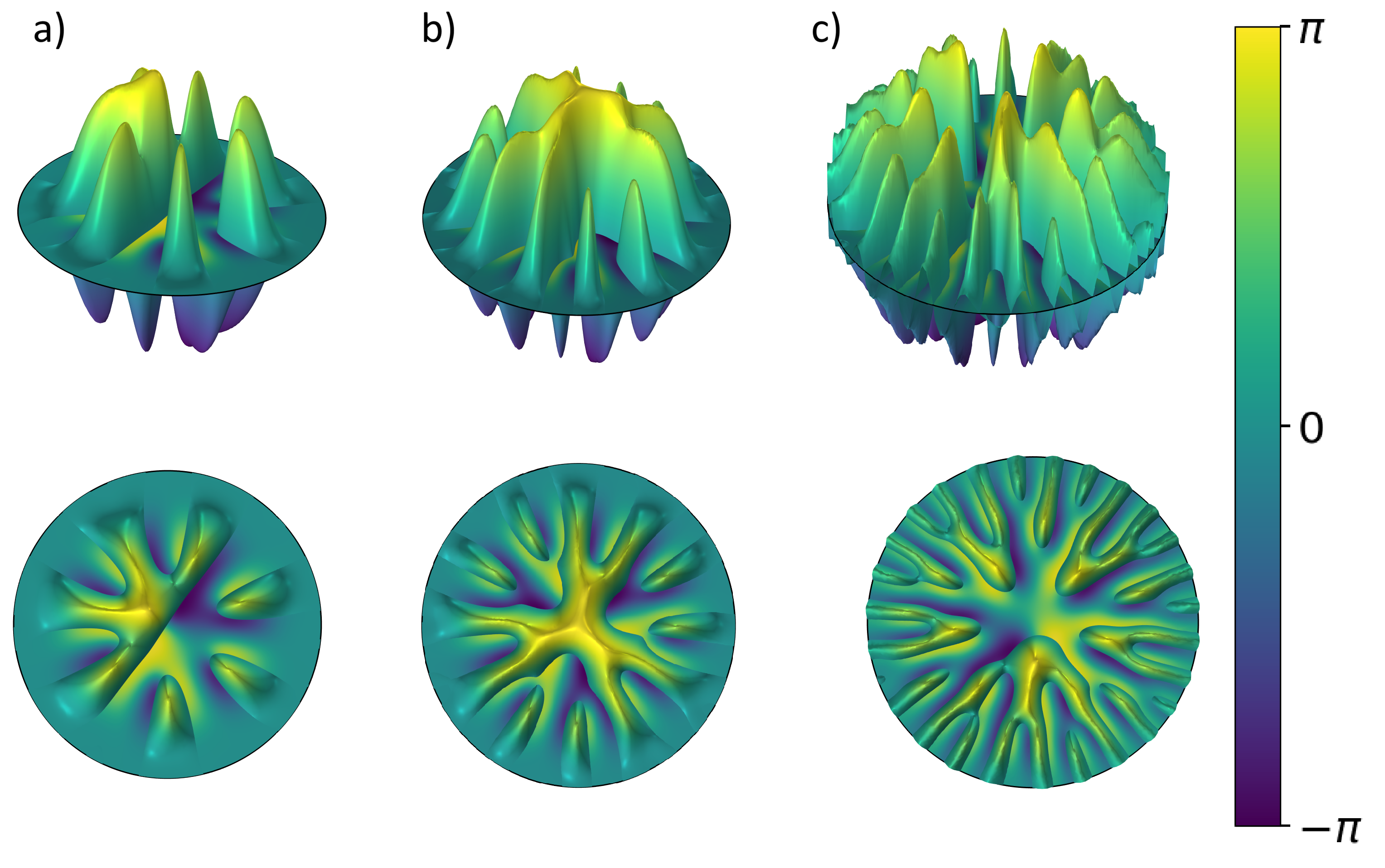}
\caption{
Phase distribution of the condensate wave function at $t=600$ ms for different rotation frequencies: (a,d) $\Omega = 0.7\bar{\omega}$, (b,e) $\Omega = 0.8\bar{\omega}$, and (c,f) $\Omega = 0.9\bar{\omega}$. Panels (a--c) show surface-rendered visualizations of the phase field, while panels (d--f) show the corresponding two-dimensional projections in the condensate plane. The phase singularities and winding patterns confirm the presence of quantized vortices and demonstrate the increase in vortex population with increasing rotation frequency.
}
\label{phase}
\end{figure}
{The time dependence of the trap ellipticity follows the stirring protocol used in the simulations. The ellipticity is initially ramped from zero to its maximum value over a time interval of $\tau=20~\mathrm{ms}$, held at the maximum value for $t_{\mathrm{off}}=300~\mathrm{ms}$, and subsequently ramped down to zero over another $20~\mathrm{ms}$. Here, $t=0$ is taken at the end of the initial ramp-up stage. Thus, the maximum ellipticity is reached at $t=0$, remains constant up to $t=300~\mathrm{ms}$, and is removed during the interval $300~\mathrm{ms}<t<320~\mathrm{ms}$. The subsequent dynamics are followed up to a total evolution time of $600~\mathrm{ms}$.
The time-dependent ellipticity of the trap is therefore written as
\begin{equation}
\epsilon_{stir}(t)=0.032\cdot\mathrm{step}1\left(\frac{t+\tau}{\tau}\right)
\left[1-\mathrm{step}1\left(\frac{t-t{\mathrm{off}}}{\tau}\right)\right],
\end{equation}
where $\tau=20~\mathrm{ms}$ and $t{\mathrm{off}}=300~\mathrm{ms}$. The corresponding transverse ellipticity parameters are obtained from
\begin{equation}
\epsilon_x(t)=
\frac{\epsilon(t)+
\sqrt{0.03(0.09)+\epsilon(t)^2-0.03(0.09)\epsilon(t)^2}}
{1-\epsilon(t)},
\end{equation}
and
\begin{equation}
\epsilon_y(t)=
\frac{-\epsilon(t)+
\sqrt{0.03(0.09)+\epsilon(t)^2-0.03(0.09)\epsilon(t)^2}}
{1+\epsilon(t)}.
\end{equation}
These parameters determine the time-dependent transverse trapping frequencies through Eq.~(\ref{total_pot}).}
To characterize the deformation of the condensate during the dynamics, we monitor the condensate ellipticity, defined as,
\begin{equation}
\epsilon_{\mathrm{BEC}}(t) =
\left|
\frac{R_x^2 - R_y^2}{R_x^2 + R_y^2}
\right|,
\end{equation}
where $R_x$ and $R_y$ are the effective radii obtained from fitting the density profile.

The angular momentum per atom is given by
\begin{equation}
\frac{\langle L_z \rangle}{N}
=\frac{1}{N}
\int \psi^* L_z \psi ,dx,dy.
\end{equation}
{The energy per particle of the condensate in the two-dimensional rotating frame is expressed as}
\begin{equation}
{E=E_{\rm kin}+E_{\rm pot}+E_{\rm int}+E_{\rm rot},}
\label{eq:energy_total}
\end{equation}
{where the kinetic, trapping, interaction, and rotational contributions per particle are given by}
 \begin{subequations}
\begin{align}
E_{\rm kin}
&=
\frac{\hbar^2}{2mN}
\int
\left|\nabla\psi(\mathbf{r},t)\right|^2
\,dx\,dy,
\label{eq:kinetic_energy}
\\
E_{\rm pot}
&=
\frac{1}{N}
\int
V(\mathbf{r},t)
\left|\psi(\mathbf{r},t)\right|^2
\,dx\,dy,
\label{eq:potential_energy}
\\
{E_{\rm int}}
&{=}
{\frac{g_{\mathrm{2D}}}{2N}
\int
\left|\psi(\mathbf{r},t)\right|^4
\,dx\,dy,}
\label{eq:interaction_energy}
\\
E_{\rm rot}
&=
-\frac{\Omega}{N}
\left\langle L_z\right\rangle,
\label{eq:rotational_energy}
\end{align}
\end{subequations}
\section{Numerical Results}
The numerical simulations of the rotating Bose--Einstein condensate are performed using the finite-element framework implemented in COMSOL Multiphysics \cite{comsol63}. While the underlying physical phenomena are well established, the finite-element formulation provides flexibility in spatial mesh refinement and in treating nonuniform trapping potentials and more general geometries, offering an alternative to commonly used uniform-grid finite-difference and split-step Fourier approaches. To assess the spatial resolution of the numerical simulations, we estimate the healing length of the condensate, which provides a characteristic length scale associated with the vortex-core structure. The healing length is defined as
\begin{equation}
\xi=\frac{\hbar}{\sqrt{2mg_{\mathrm{2D}}n}},
\end{equation}
{where \(m\) is the atomic mass, \(g_{\mathrm{2D}}\) is the effective two-dimensional interaction strength, and \(n\) is the local condensate density. Using the peak equilibrium density \(n_0=79\,\mu\mathrm{m}^{-2}\), obtained at the trap centre \((x,y)=(0,0)\), together with \(g_{\mathrm{2D}}=1.234\times10^{-44}\,\mathrm{J\,m^2}\), we obtain \(\xi_0\simeq0.199\,\mu\mathrm{m}\). The minimum element size of the computational mesh is \(h_{\min}=0.0041\,\mu\mathrm{m}\),} corresponding to a nominal ratio \(h_{\min}/\xi_0\simeq0.0206\). 
The calculations are performed on a circular two-dimensional domain of radius \(1.6R_{\mathrm{TF}}\), using quadratic Lagrange finite elements with a free-triangular Delaunay mesh. The computational mesh is refined in the central region according to the Thomas--Fermi radius, with characteristic mesh sizes of \(R_{\mathrm{TF}}/10\) for \(r<1.3R_{\mathrm{TF}}\) and \(R_{\mathrm{TF}}/7\) outside this region. {To establish the robustness of the numerical results, the spatial convergence examined by repeating the calculations with progressively refined meshes, while temporal convergence examined by reducing the maximum time step. In both cases, the physical parameters and other numerical settings were kept unchanged. The resulting density distributions and vortex configurations, together with the associated physical observables, showed no appreciable changes upon spatial and temporal refinement, indicating that the reported results are robust against the chosen numerical discretization.}
{The influence of the computational-domain size was further analysed by repeating the simulations in an enlarged spatial domain. For \(\Omega=0.7\omega_\perp\) and \(0.8\omega_\perp\), the condensate density distributions remain essentially unchanged upon domain enlargement. At 
\(\Omega=0.9\omega_\perp\), however, the enlarged domain reduces the influence of the computational boundaries on the condensate distribution. This comparison is particularly relevant at higher rotation frequencies, where the spatial extent of the condensate becomes more sensitive to the computational boundaries. The primary analysis in this work focuses on vortex-lattice formation at \(\Omega=0.7\omega_\perp\), which is directly relevant to the experimental observations considered here.}

The stationary condensate is obtained by starting from the non-interacting ground-state eigenfunction and using an auxiliary sweep with \(N=1\), \(10\), and \(1.5\times10^{5}\). The resulting stationary state is then used as the initial condition for the time-dependent calculations. {The transient simulations are performed for a total evolution time of \(600\) ms. The time-dependent equation is solved using an implicit Generalized-\(\alpha\) time-integration scheme with strict time stepping, a linear predictor, and a high-frequency amplification factor of \(0.75\). The relative tolerance is set to \(5\times10^{-4}\), and the maximum time step is restricted to \(t_{\mathrm{trap}}/9\), where \(t_{\mathrm{trap}}=1/\omega_\perp\) is the characteristic trapping time.} The initial time step is selected automatically by the solver. The nonlinear system is solved using the automatic Newton method with a maximum of 100 iterations.

Since the Gross--Pitaevskii equation is nonlinear and time dependent, the numerical solution is obtained through a sequence of studies to facilitate convergence. The overall computational procedure consists of four stages: an eigenvalue study, a stationary nonlinear study, a time-dependent study, and an optimization study.
The initial stage involves solving the linear Schrödinger eigenvalue problem for the noninteracting condensate. In this step, the interaction energy term is temporarily disabled, reducing the governing equation to the linear Schrödinger equation in the harmonic trapping potential. The eigenvalue solver computes the lowest-energy eigenstate corresponding to the ground state of the trapped condensate. This solution provides a smooth initial wave function for the subsequent nonlinear calculation. The eigenvalue scaling is chosen using the transverse trap energy, $\hbar\omega_t$, to improve the convergence of the eigenvalue solver. The interaction term is then introduced and the stationary Gross--Pitaevskii equation is solved. The nonlinear interaction energy is included through the density-dependent term $g|\psi|^2/L$, where $L$ represents the effective condensate thickness along the axial direction. To facilitate convergence at large atom numbers, an auxiliary sweep is employed with the condensate atom number increased from a small value to the desired value. The stationary solution is normalized through a global equation that enforces the prescribed total number of atoms. Fig.~\ref{TF} shows the condensate density profile along the $x$-direction together with the corresponding Thomas--Fermi approximation given by Eq.~(\ref{appr}). The numerical solution closely follows the Thomas--Fermi profile in the central region of the condensate, indicating that the interaction energy dominates over the kinetic energy in this regime.
\begin{figure}[t]
\centering
\includegraphics[width=0.5\textwidth]{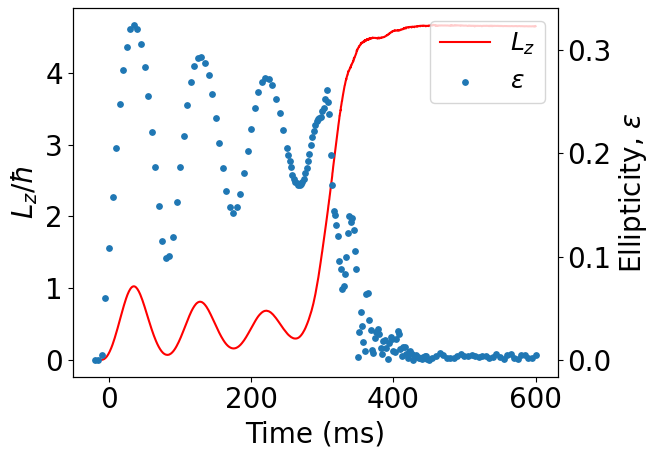}
\caption{Time evolution of the ellipticity parameter $\epsilon_{\mathrm{BEC}}(t)$ and angular momentum per atom for the rotation frequency $\Omega = 0.7\bar{\omega}$. The initial oscillatory behavior corresponds to the excitation of collective quadrupole modes induced by the rotating anisotropic trap.
}
\label{ang_mom_0.7}
\end{figure}
\begin{figure}[t]
\centering
\includegraphics[width=0.5\textwidth]{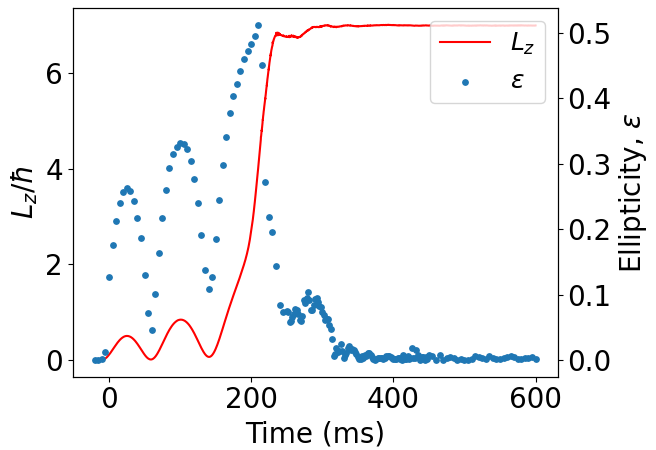}
\caption{Time evolution for $\Omega = 0.8\bar{\omega}$. Rapid angular momentum growth and earlier vortex nucleation lead to a higher saturated angular momentum.
}
\label{ang_mom_0.8}
\end{figure}

\begin{figure*}[t]
\centering
\includegraphics[width=1.0\textwidth]{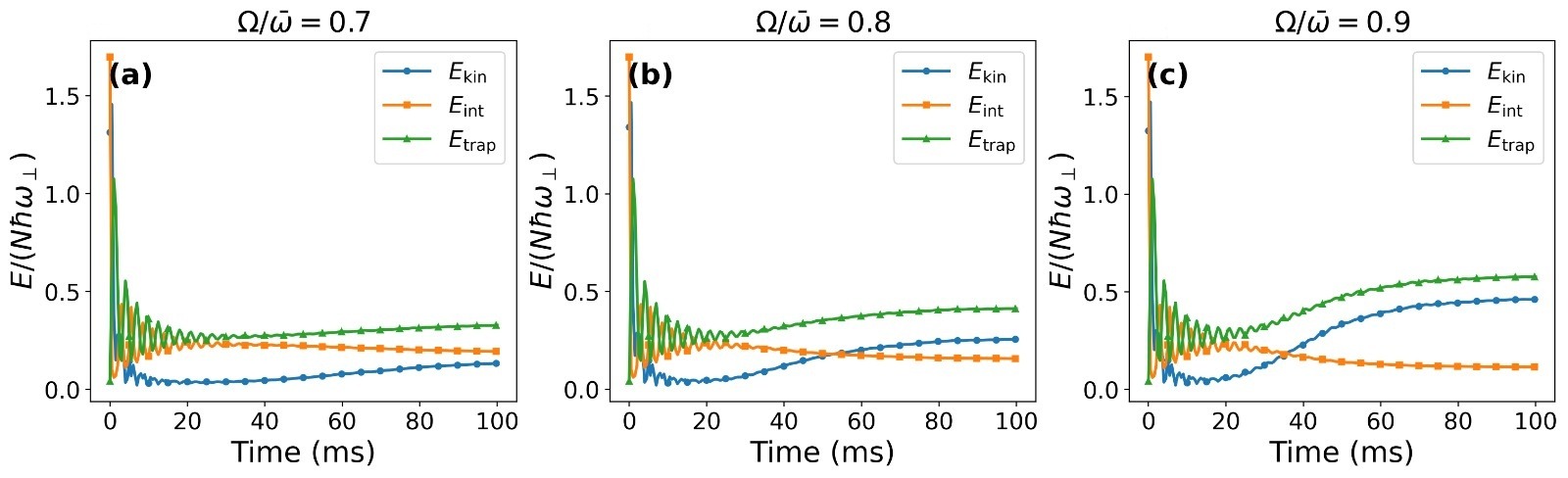}
\caption{{Time evolution of the energy components for the rotating Bose--Einstein condensate at different rotation frequencies, $\Omega/\bar{\omega}=0.7$, $0.8$, and $0.9$. The kinetic ($E_{\rm kin}$), interaction ($E_{\rm int}$), and trapping ($E_{\rm trap}$) energies are shown as functions of time, illustrating the redistribution of energy associated with the rotational dynamics and vortex-lattice formation. All energies are expressed per particle in units of $\hbar\omega_\perp$.}}
\label{Energy}
\end{figure*}

Small deviations near the condensate boundary arise due to the contribution of the kinetic energy term, which becomes significant near the edges where the density approaches zero. The good agreement between the numerical solution and the Thomas--Fermi approximation confirms the validity of the chosen computational domain, mesh resolution, and nonlinear solution procedure. The stationary condensate profile obtained in this stage serves as the initial condition for the subsequent time-dependent simulation. {The dependence of the dimensionless Thomas--Fermi chemical potential $\mu_{\mathrm{TF}}/\hbar\omega_t$ on the condensate atom number is examined for the stationary non-rotating condensate, as shown in Fig. (\ref{mu_vs_N}). The chemical potential increases monotonically with atom number due to the growing contribution of the nonlinear mean-field interaction. Within the two-dimensional Thomas--Fermi approximation, the chemical potential follows the predicted scaling $\mu_{\mathrm{TF}}\propto N^{1/2}$ for fixed interaction strength. This analytical estimate is used to determine the characteristic condensate parameters for the initial state. In the rotating-frame time-dependent simulation, the chemical potential is dynamically adjusted to conserve the total number of condensate atoms during the dissipative evolution.} Next stage consists of solving the full dissipative GP equation in the rotating frame. Rotation is incorporated through the rotating-frame
formulation, which introduces the term $-\Omega L_z$ into the governing
equation and a phenomenological damping term characterized by the parameter $\gamma$ is also included in order to allow relaxation toward low-energy vortex-lattice states. 
The time evolution is solved using a fully coupled time-dependent solver with adaptive time stepping. The ellipticity of the stirring potential is varied smoothly in time using step functions in order to reproduce the experimental ramping protocol. Although the ellipticity parameters vary with time, the total area of the elliptical trap remains approximately constant throughout the evolution. This prevents artificial compression or expansion of the condensate during the stirring process and allows the rotational dynamics to be studied independently of large density variations. The condensate evolution is monitored through the particle density profile and the angular momentum per atom throughout the simulation. The dynamical evolution of the condensate density profile for different rotation frequencies is shown in Fig.~(\ref{lat_state}). For $\Omega = 0.7\bar{\omega}$ shown in panel (a), the condensate initially undergoes a collective quadrupole deformation induced by the rotating anisotropic trap. At approximately $t=30$ ms, the initially symmetric condensate becomes elliptically elongated, indicating the excitation of the quadrupole mode. As the evolution proceeds, the amplitude of the deformation increases and the condensate boundary becomes dynamically unstable, leading to the appearance of surface ripples near the boundary of the condensate. These surface excitations subsequently evolve into quantized vortices that penetrate into the condensate. {At later times, the vortices develop a spatial arrangement exhibiting features characteristic of a triangular lattice. By \(t=600\) ms, a relatively well-organized vortex-lattice configuration with an occupied central vortex position is observed, showing qualitative agreement with the experimentally observed rotating condensate reported in Ref.~\cite{madison2001stationary}.} For the higher rotation frequency $\Omega = 0.8\bar{\omega}$ illustrated in panel (b), vortex nucleation occurs at earlier times compared
to the $\Omega = 0.7\bar{\omega}$ case.
{The increase in vortex population is consistent with the
rotating-frame energetics, in which the contribution $-\Omega L_z$ favors
configurations carrying angular momentum. Consequently, a more developed vortex lattice structure at $t=600$ ms.}
For $\Omega = 0.9\bar{\omega}$ (Fig.~\ref{lat_state}(c)), the condensate
supports an even larger vortex population.
{At such high rotation frequencies, the lowest-Landau-level description may become relevant; however, establishing this regime requires a quantitative assessment of the interaction energy relative to the Landau-level spacing, along with the effects of residual confinement and finite particle number. The possible connection to the lowest-Landau-level regime therefore remains an interesting direction for further investigation
\cite{fetter2007lowest}.}
\begin{figure*}[t]
\centering
\includegraphics[width=1.0\textwidth]{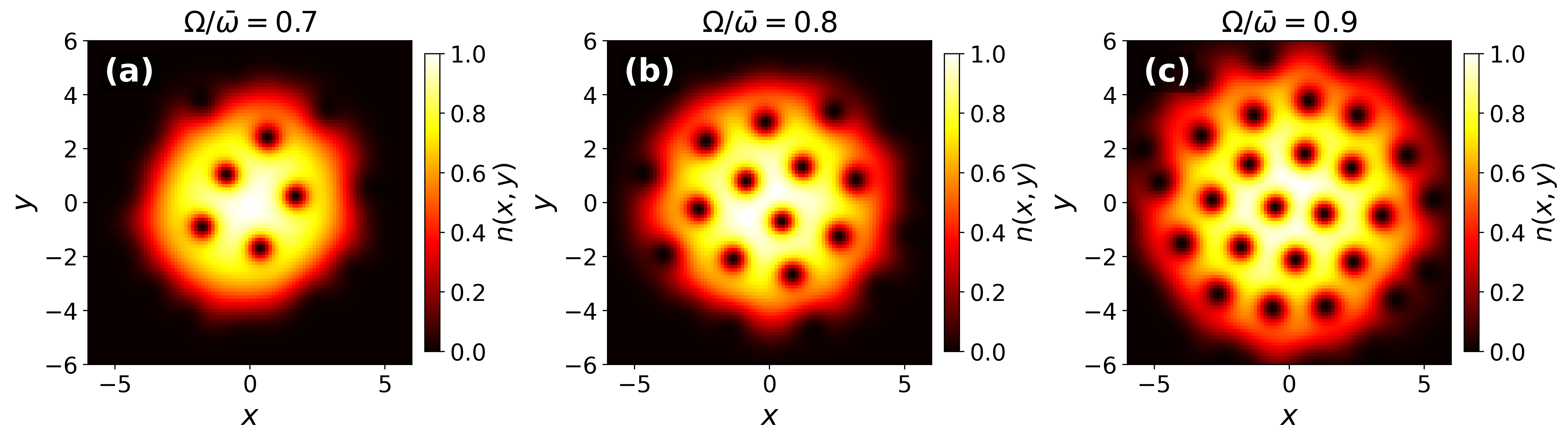}
\includegraphics[width=1.0\textwidth]{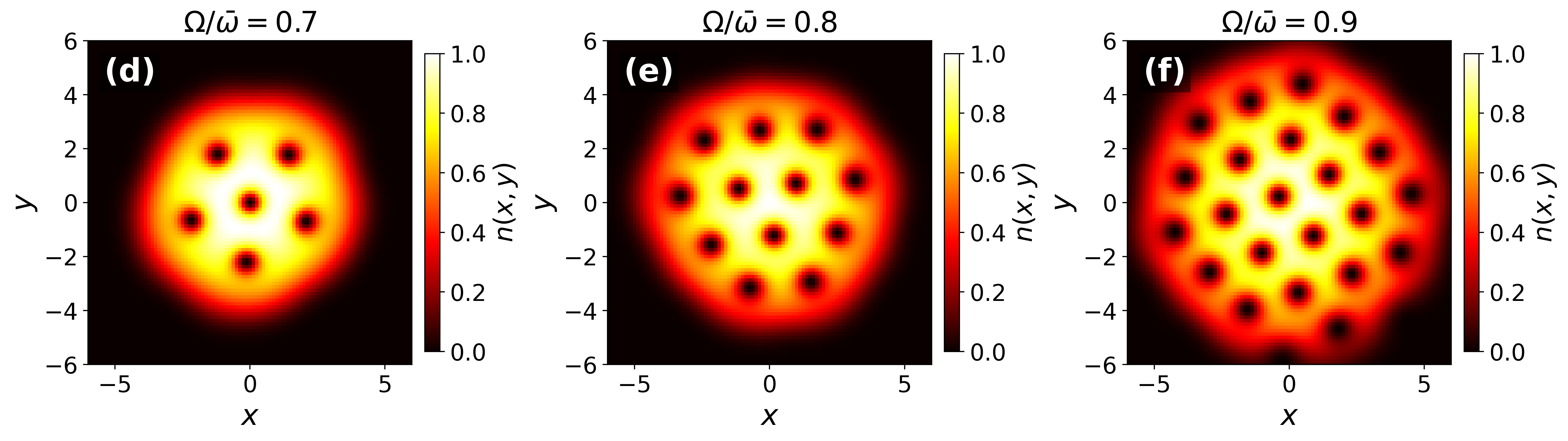}
\caption{{Density profiles of the rotating BEC at different rotation frequencies, $\Omega/\omega_\perp=0.7$, $0.8$, and $0.9$, and different time period obtained via split-step Fourier method. The physical parameters used in the simulations are identical to those employed in the corresponding COMSOL calculations. Panel (a) - (c) corresponds to time $t=100$ms, while the panel (d) - (f) shows for $t=600$ms.}}
\label{density}
\end{figure*}
In the superfluid state, the condensate wave function can be expressed as $\psi=\sqrt{n}e^{iS}$, where $S$ denotes the phase. The superfluid velocity is proportional to the phase gradient, and vortices appear as phase singularities around which the phase changes by $2\pi$. The phase distribution of the condensate wave function at $t=600$ ms for different rotation frequencies is shown in Fig.~\ref{phase}. The upper panels represent surface-rendered visualizations of the phase field, while the lower panels show the corresponding two-dimensional projections in the condensate plane. Although the condensate is modeled within a quasi-two-dimensional framework, the surface representation is used to illustrate the spatial variation of the condensate phase more clearly. The phase profiles confirm the formation of quantized vortices in the rotating condensate. 
\begin{table}[!htbp]
\centering
\begin{tabular}{ccccccc}
\hline
$\Omega/\bar{\omega}$ &
$R_x^{\rm TF}$ ($\mu$m) &
$R_y^{\rm TF}$ ($\mu$m) &
$A_{\rm TF}$ ($\mu$m$^2$) &
$N_v^{\rm num}$ &
$N_v^{\rm F}$ &
Error (\%) \\
\hline
0.7 & 4.267 & 4.267 & 57.20 & 7 & 19.68 & 64.43 \\
0.8 & 4.267 & 4.267 & 57.20 & 13 & 22.49 & 42.20 \\
\hline
\end{tabular}
\caption{{Comparison of the numerically obtained vortex number,
$N_v^{\rm num}$, with the Feynman estimate, $N_v^{\rm F}$.
The radii $R_x^{\rm TF}$ and $R_y^{\rm TF}$ are obtained from
the initial nonrotating Thomas--Fermi density profile and define
the reference area $A_{\rm TF}=\pi R_x^{\rm TF}R_y^{\rm TF}$.
The percentage deviation is calculated relative to $N_v^{\rm F}$.}}
\label{tab}
\end{table}
{To provide a quantitative assessment of vortex formation, we compare the numerically obtained vortex number with the Feynman vortex-density relation,}
\begin{equation}
{n_v=\frac{m\Omega}{\pi\hbar},}
\end{equation}
which gives
\begin{equation}
{N_v^{\rm F}
=\frac{m\Omega A}{\pi\hbar},}
\end{equation}
%%%%%%%%%%%%%%%%%%%%%%%%%%%%%%%%%%%%%%%%%%%%%%%%%%%%%%%%%%%%%%%%%%%%%%%%%%
{where $A=\pi R_xR_y$ denotes the transverse condensate area. For $\Omega/\omega_\perp=0.7$ and $0.8$, the corresponding Feynman estimates are $N_v^{\rm F}=19.68$ and $22.49$, respectively, whereas the simulations yield $N_v^{\rm num}=7$ and $13$. The corresponding deviations are $64.43\%$ and $42.20\%$. Thus, although the calculated vortex number increases with rotation frequency, the finite-size numerical condensate contains fewer vortices than the idealized Feynman estimate. This difference can arise because the Feynman relation describes the coarse-grained vortex density of a sufficiently large, uniformly rotating superfluid, whereas the present system has a finite condensate, a nonuniform density profile, and a finite-duration stirring protocol. The comparison therefore provides a quantitative benchmark for the simulated vortex nucleation rather than an exact equality expected for the finite trapped system.The time evolution of the angular momentum per atom and the ellipticity parameter for different rotation frequencies, $\Omega=0.7\bar{\omega}$ and $\Omega=0.8\bar{\omega}$, are shown in Figs.~\ref{ang_mom_0.7} and \ref{ang_mom_0.8}, respectively. For $\Omega=0.7\bar{\omega}$, the angular momentum initially exhibits oscillatory behavior associated with the excitation of collective quadrupole dynamics in the condensate. The initial deformation of the condensate is induced by the time-dependent ramping of the rotating anisotropic trap. During this stage, the angular momentum transferred to the condensate remains relatively small. As the evolution proceeds, the angular momentum increases gradually and eventually approaches a nearly saturated value, corresponding to the subsequent formation of a vortex lattice. The condensate ellipticity also exhibits pronounced oscillations at early times as a consequence of the deformation and subsequent collective response of the condensate in the rotating anisotropic trap. With the onset of vortex nucleation and the redistribution of angular momentum, the amplitude of the ellipticity oscillations decreases progressively and eventually approaches zero, indicating that the condensate becomes more azimuthally symmetric after vortex-lattice formation.
{The calculated deformation of the condensate follows the experimentally observed behavior \cite{madison2001stationary}, demonstrating that the present numerical implementation captures not only the subsequent vortex dynamics but also the deformation preceding vortex nucleation.}
A similar dynamical behavior is observed for the higher rotation frequency $\Omega=0.8\bar{\omega}$. In this case, the angular momentum reaches a larger saturated value, accompanied by earlier vortex nucleation. The ellipticity oscillations also exhibit a comparatively smaller amplitude and decay more rapidly, followed by the development of the vortex lattice at an earlier stage of the evolution. {The kinetic, trapping, interaction, energy contributions are calculated using Eq.~(\ref{Energy}). For $\Omega/\omega_\perp=0.7$, shown in panel (a), the kinetic and trapping energies exhibit oscillatory behaviour during the initial stage of the evolution, reflecting the dynamical response of the condensate to the rotating perturbation. As the evolution proceeds, both contributions show an overall increase. In contrast, the interaction energy decreases after the initial oscillatory stage. A similar behaviour is observed for $\Omega/\omega_\perp=0.8$ and $0.9$, shown in panels (b) and (c), respectively. However, with increasing rotation frequency, the amplitudes of the kinetic and trapping energies increase, whereas the interaction energy exhibits a further decrease. The rotational contribution is determined by the angular momentum per particle and is therefore directly related to its evolution shown in Fig.~6.} 
{For comparison with the COMSOL simulations, an independent numerical implementation based on the split-step Fourier method is also employed. In this approach, the rotating Gross–Pitaevskii equation is first solved using imaginary-time propagation on a \(128\times128\) spatial grid, with the same physical parameters as those used in the COMSOL calculations. The norm is maintained at a fixed value during the imaginary-time evolution, which is continued until the chemical potential and energy converge. The resulting wavefunction is subsequently used as the initial condition for real-time propagation. In the COMSOL implementation, the initial condensate state is obtained separately through a stationary-state calculation and is then used to initiate the time-dependent evolution. Thus, the procedures employed to prepare the initial condensate states are different, although the physical parameters are kept identical. Since vortex nucleation is sensitive to the initial condensate state and perturbations, these differences are relevant when interpreting the variations in the nucleation dynamics obtained from the two implementations.} The formation of vortex-lattice states using the split-step Fourier method for different values of $\Omega$ and evolution times, as shown in Fig.~(\ref{density}). In contrast to the COMSOL-based simulations, where vortex nucleation occurs at a later stage of the evolution, the split-step Fourier simulations exhibit vortex nucleation at an earlier time, with vortices appearing around $t=100$~ms. The subsequent evolution leads to the formation of vortex-lattice states whose overall structure is consistent with the increase in rotation frequency. However, differences in the vortex configurations and nucleation dynamics are observed between the split-step Fourier, COMSOL-based, and experimental results. The split-step Fourier simulations therefore provide an additional numerical comparison of the vortex nucleation dynamics and vortex-lattice formation for different rotation frequencies.}
%%%%%%%%%%%%%%%%%%%%%%%%%%%%%%%%%%%%%%%%%%%%%%%%%%%%%%%%%%%%%%%%%%%%%%%%%%
\section{Conclusion}
We have numerically investigated the dynamical evolution of vortex lattice states in rotating Bose--Einstein condensates within the framework of the dissipative Gross--Pitaevskii equation using the finite-element method implemented in COMSOL Multiphysics. The simulations successfully reproduce the major stages of vortex-lattice formation observed in rotating condensates, including the initial quadrupole deformation induced by the rotating anisotropic trap, the subsequent development of surface instabilities, and the eventual stabilization of ordered vortex-lattice configurations. The time evolution of the ellipticity parameter and angular momentum per atom provides clear evidence for the dynamical processes leading to vortex formation. In particular, the gradual decay of the ellipticity together with the rapid increase in angular momentum indicates the transfer of rotational energy from collective condensate deformation into quantized vortex motion. The phase profiles further confirm the presence of quantized circulation through the appearance of phase singularities and characteristic $2\pi$ phase winding around the vortex cores. {A systematic comparison for the rotation frequencies \(\Omega = 0.7\omega_{\perp}\), \(0.8\omega_{\perp}\), and \(0.9\omega_{\perp}\) demonstrates that increasing the rotation frequency enhances vortex nucleation and leads to configurations with a larger vortex population. However, an increase in vortex number does not necessarily imply a corresponding increase in lattice ordering. In particular, at \(\Omega=0.9\omega_{\perp}\), although a larger vortex population is observed, a clearly ordered lattice is not established. At this high rotation frequency, the possible connection to the lowest-Landau-level regime requires further examination of the relevant energy scales, particularly the interaction energy relative to the Landau-level spacing of order \(2\hbar\Omega\), as well as the effects of residual confinement and finite particle number. Therefore, the present results do not establish the attainment of the lowest-Landau-level regime, which remains an interesting direction for future investigation.} The obtained vortex-lattice structures show good qualitative agreement with experimentally observed rotating condensates. The stationary condensate density profile also shows good agreement with the Thomas--Fermi approximation in the bulk region of the condensate, validating the numerical implementation and nonlinear solution procedure adopted in this work. The present stage computational framework consisting of eigenvalue initialization, stationary nonlinear solution, and time-dependent rotating-frame evolution provides a stable and effective approach for investigating vortex dynamics in rotating Bose--Einstein condensates. The present study demonstrates that finite-element implementations of the dissipative Gross--Pitaevskii equation provide an effective computational framework for investigating quantum-fluid dynamics in trapped Bose-Einstein condensates. The approach can be extended in future studies to more complex trapping geometries, including toroidal, anharmonic, and optical-lattice potentials, as well as to investigations of multicomponent and interacting vortex systems.

\section{AUTHOR CONTRIBUTIONS}
Pranav P Pillai: Conceptualization, methodology, literature
review, data analysis, formal analysis, statistical analysis,
S.S. Veni : Visualization, Investigation, Validation,
Writing, Reviewing and Editing. The authors have approved
the final manuscript.

\section{Data Availability}
All data supporting the findings of this study, including numerical simulation results, are available from the corresponding author upon reasonable request

\section{DECLARATIONS}
The authors declare no competing interests.

\bibliography{cleaned}

@article{tsubota2002vortex,
  title={Vortex lattice formation in a rotating Bose-Einstein condensate},
  author={Tsubota, Makoto and Kasamatsu, Kenichi and Ueda, Masahito},
  journal={Phys. Rev. A.},
  volume={65},
  number={2},
  pages={023603},
  year={2002},
  publisher={APS}
}

@article{fetter2009rotating,
  title={{Rotating trapped bose--einstein condensates}},
  author={{A. L. Fetter}},
  journal={{Rev. Mod. Phys.}},
  volume={{81}},
  number={{2}},
  pages={{647}},
  year={{2009}},
  publisher={APS}
}

@article{fetter2010vortices,
  title={Vortices and dynamics in trapped Bose-Einstein condensates},
  author={Fetter, Alexander L},
  journal={J. Low Temp. Phys.},
  volume={161},
  number={5},
  pages={445--459},
  year={2010},
  publisher={Springer}
}

@article{madison2001stationary,
  title={Stationary states of a rotating Bose-Einstein condensate: Routes to vortex nucleation},
  author={Madison, Kirk W and Chevy, Fr{\'e}d{\'e}ric and Bretin, Vincent and Dalibard, Jean},
  journal={Phys. Rev. Lett.},
  volume={86},
  number={20},
  pages={4443},
  year={2001},
  publisher={APS}



}

@article{onsager1949statistical,
  title={Statistical hydrodynamics},
  author={Onsager, Lars},
  journal={Il Nuovo Cimento},
  volume={6},
  number={2},
  pages={279--287},
  year={1949}
}

@incollection{feynman1955chapter,
  title={Chapter II Application of Quantum Mechanics to Liquid Helium},
  author={Feynman, Richard P.},
  booktitle={Prog. Low Temp. Phys.},
  volume={1},
  pages={17--53},
  year={1955},
  publisher={Elsevier}
}

@article{anderson1995observation,
  title={Observation of Bose-Einstein condensation in a dilute atomic vapor},
  author={Anderson, M. H. and Ensher, J. R. and Matthews, M. R. and Wieman, C. E. and Cornell, E. A.},
  journal={Science},
  volume={269},
  number={5221},
  pages={198--201},
  year={1995}
}

@article{davis1995bose,
  title={Bose-Einstein condensation in a gas of sodium atoms},
  author={Davis, K. B. and Mewes, M.-O. and Andrews, M. R. and van Druten, N. J. and Durfee, D. S. and Kurn, D. M. and Ketterle, W.},
  journal={Phys. Rev. Lett.},
  volume={75},
  number={22},
  pages={3969--3973},
  year={1995}
}

@article{matthews1999vortices,
  title={Vortices in a Bose-Einstein condensate},
  author={Matthews, M. R. and Anderson, B. P. and Haljan, P. C. and Hall, D. S. and Wieman, C. E. and Cornell, E. A.},
  journal={Phys. Rev. Lett.},
  volume={83},
  number={13},
  pages={2498--2501},
  year={1999}
}

@article{madison2000vortex,
  title={Vortex formation in a stirred Bose-Einstein condensate},
  author={Madison, K. W. and Chevy, F. and Wohlleben, W. and Dalibard, J.},
  journal={Phys. Rev. Lett.},
  volume={84},
  number={5},
  pages={806--809},
  year={2000}
}

@article{fetter2001vortices,
  title={Vortices in an imperfect Bose gas. IV. Translational velocity},
  author={Fetter, Alexander L.},
  journal={Physical Review},
  volume={162},
  number={1},
  pages={143--153},
  year={1967}
}

@article{abo2001observation,
  title={Observation of vortex lattices in Bose-Einstein condensates},
  author={Abo-Shaeer, J. R. and Raman, C. and Vogels, J. M. and Ketterle, W.},
  journal={Science},
  volume={292},
  number={5516},
  pages={476--479},
  year={2001}
}

@book{pitaevskii2003bose,
  title={Bose-Einstein Condensation},
  author={Pitaevskii, L. P. and Stringari, S.},
  year={2003},
  publisher={Oxford University Press}
}

@book{pethick2008bose,
  title={Bose-Einstein Condensation in Dilute Gases},
  author={Pethick, C. J. and Smith, H.},
  edition={2nd},
  year={2008},
  publisher={Cambridge University Press}
}

@book{donnelly1991quantized,
  title={Quantized Vortices in Helium II},
  author={Donnelly, Russell J.},
  year={1991},
  publisher={Cambridge University Press}
}

@article{liu2023higher,
  title={Higher-charged vortex solitons in harmonic potential},
  author={Liu, Dongshuai and Gao, Yanxia and Fan, Dianyuan and Zhang, Lifu},
  journal={Chaos, Solitons \& Fractals},
  volume={171},
  pages={113422},
  year={2023},
  publisher={Elsevier}
}

@article{brito2020breakup,
  title={Breakup of rotating asymmetric quartic-quadratic trapped condensates},
  author={Brito, Leonardo and Andriati, Alex and Tomio, Lauro and Gammal, Arnaldo},
  journal={Phy. Rev. A},
  volume={102},
  number={6},
  pages={063330},
  year={2020},
  publisher={APS}
}

@article{yakimenko2015vortices,
  title={Vortices in a toroidal Bose-Einstein condensate with a rotating weak link},
  author={Yakimenko, AI and Bidasyuk, YM and Weyrauch, M and Kuriatnikov, YI and Vilchinskii, SI},
  journal={Phy. Rev. A},
  volume={91},
  number={3},
  pages={033607},
  year={2015},
  publisher={APS}
}

@article{yakimenko2015vortex,
  title={Vortex excitation in a stirred toroidal Bose-Einstein condensate},
  author={Yakimenko, AI and Isaieva, KO and Vilchinskii, SI and Ostrovskaya, EA},
  journal={Phy. Rev. A},
  volume={91},
  number={2},
  pages={023607},
  year={2015},
  publisher={APS}
}

@article{sanjay2026toroidal,
  title={Toroidal confinement and beyond: Vorticity-defined morphologies of dipolar Dy 164 quantum droplets},
  author={Sanjay, S and Veni, S Saravana and Malomed, Boris A},
  journal={Phy. Rev. E},
  volume={113},
  number={3},
  pages={034205},
  year={2026},
  publisher={APS}
}

@article{silva2022vortex,
  title={Vortex generation in stirred binary Bose-Einstein condensates},
  author={Da Silva, Anac{\'e} N and Kumar, R Kishor and Bradley, Ashton S and Tomio, Lauro},
  journal={Physical Review A},
  volume={107},
  number={3},
  pages={033314},
  year={2023},
  publisher={APS}
}

@article{tsuzuki2023three,
  title={Three-dimensional analysis of vortex-lattice formation in rotating Bose--Einstein condensates using smoothed-particle hydrodynamics},
  author={Tsuzuki, Satori and Itoh, Eri and Nishinari, Katsuhiro},
  journal={J. Phys. Commun.},
  volume={7},
  number={12},
  pages={121001},
  year={2023},
  publisher={IOP Publishing}
}

@article{mithun2016disorder,
  title={Disorder-induced vortex lattice melting in a Bose-Einstein condensate},
  author={Mithun, T and Porsezian, K and Dey, Bishwajyoti},
  journal={Physical Review A},
  volume={93},
  number={1},
  pages={013620},
  year={2016},
  publisher={APS}
}

@article{deekshita2025synergistic,
  title={Synergistic effects of spin-orbit coupling and intercomponent interactions in two-component (2+ 1) D photonic fields},
  author={Deekshita, Suri and Sanjay, S and Veni, S Saravana and Tabi, Conrad B and Kofan{\'e}, Timol{\'e}on C},
  journal={Chaos, Solitons \& Fractals},
  volume={199},
  pages={116806},
  year={2025},
  publisher={Elsevier}
}

@article{donadello2014observation,
  title={Observation of solitonic vortices in Bose-Einstein condensates},
  author={Donadello, Simone and Serafini, Simone and Tylutki, Marek and Pitaevskii, Lev P and Dalfovo, Franco and Lamporesi, Giacomo and Ferrari, Gabriele},
  journal={Physical review letters},
  volume={113},
  number={6},
  pages={065302},
  year={2014},
  publisher={APS}
}

@article{wilson2015situ,
  title={In situ imaging of vortices in Bose-Einstein condensates},
  author={Wilson, Kali E and Newman, Zachary L and Lowney, Joseph D and Anderson, Brian P},
  journal={Physical Review A},
  volume={91},
  number={2},
  pages={023621},
  year={2015},
  publisher={APS}
}

@article{leanhardt2002imprinting,
  title={Imprinting vortices in a Bose-Einstein condensate using topological phases},
  author={Leanhardt, AE and G{\"o}rlitz, A and Chikkatur, AP and Kielpinski, David and Shin, Y-i and Pritchard, DE and Ketterle, W},
  journal={Physical review letters},
  volume={89},
  number={19},
  pages={190403},
  year={2002},
  publisher={APS}
}

@article{dalfovo1999theory,
  title={Theory of Bose-Einstein condensation in trapped gases},
  author={Dalfovo, Franco and Giorgini, Stefano and Pitaevskii, Lev P and Stringari, Sandro},
  journal={Reviews of modern physics},
  volume={71},
  number={3},
  pages={463},
  year={1999},
  publisher={APS}
}

@article{ghosh2004vortex,
  title={Vortex formation in a fast rotating Bose-Einstein condensate},
  author={Ghosh, Tarun Kanti},
  journal={Physical Review A—Atomic, Molecular, and Optical Physics},
  volume={69},
  number={4},
  pages={043606},
  year={2004},
  publisher={APS}
}

@article{mithun2013vortex,
  title={Vortex dynamics in cubic-quintic Bose-Einstein condensates},
  author={Mithun, T and Porsezian, K and Dey, Bishwajyoti},
  journal={Physical Review E—Statistical, Nonlinear, and Soft Matter Physics},
  volume={88},
  number={1},
  pages={012904},
  year={2013},
  publisher={APS}
}

@article{nilsen2005vortices,
  title={Vortices in atomic bose-einstein condensates in the large-gas-parameter region},
  author={Nilsen, JK and Mur-Petit, Jordi and Guilleumas, Montserrat and Hjorth-Jensen, M and Polls, A},
  journal={Physical Review A—Atomic, Molecular, and Optical Physics},
  volume={71},
  number={5},
  pages={053610},
  year={2005},
  publisher={APS}
}

@article{nikolaou2023rotating,
  title={Rotating quantum droplets confined in a harmonic potential},
  author={Nikolaou, S and Kavoulakis, GM and {\"O}gren, Magnus},
  journal={Physical Review A},
  volume={108},
  number={5},
  pages={053309},
  year={2023},
  publisher={APS}
}

@article{nikolaou2024rapidly,
  title={Rapidly rotating quantum droplets confined in a harmonic potential},
  author={Nikolaou, S and Kavoulakis, GM and {\"O}gren, Magnus},
  journal={Physical Review A},
  volume={110},
  number={4},
  pages={043302},
  year={2024},
  publisher={APS}
}

@article{stock2005bose,
  title={Bose-Einstein condensates in fast rotation},
  author={Stock, Sabine and Battelier, Baptiste and Bretin, Vincent and Hadzibabic, Zoran and Dalibard, Jean},
  journal={Laser Physics Letters},
  volume={2},
  number={6},
  pages={275--284},
  year={2005}
}

@article{peretti2023direct,
  title = {{Direct visualization of the quantum vortex lattice structure, oscillations, and destabilization in rotating $^4$He}},
  author = {{C. Peretti and J. Vessaire and {\'E}. Durozoy and M. Gibert}},
  journal = {{Science Advances}},
  volume = {{9}},
  number = {{30}},
  pages = {{eadh2899}},
  year = {{2023}},
  publisher = {{American Association for the Advancement of Science}}
}

@article{makinen2023rotating,
  title={{Rotating quantum wave turbulence}},
  author={{J. T. M{\"a}kinen, S. Autti, P. J. Heikkinen, J. J. Hosio, R. H{\"a}nninen, V. S. L{’}vov, P. M. Walmsley, V. V. Zavjalov, and V. B. Eltsov}},
  journal={{Nature physics}},
  volume={{19}},
  number={{6}},
  pages={{898}},
  year={{2023}},
  publisher={Nature Publishing Group UK London}
}

@article{estrada2025many,
  title={{The many faces of rotating quantum turbulence}},
  author={{J. A. Estrada, M. E. Brachet, and P. D. Mininni}},
  journal={{arXiv preprint arXiv:2506.16358}},
  year={{2025}}
}

@article{amette2025vortex,
  title={{Vortex{-}lattice melting and critical temperature shift in rotating Bose{--}Einstein condensates}},
  author={{J. Amette Estrada, M. E. Brachet, and P. D. Mininni}},
  journal={{Physical Review A}},
  volume={{111}},
  number={{2}},
  pages={{023304}},
  year={{2025}},
  publisher={APS}
}

@article{coddington2003observation,
  title={{Observation of Tkachenko oscillations in rapidly rotating Bose--Einstein condensates}},
  author={{I. Coddington, P. Engels, V. Schweikhard, and E. A. Cornell}},
  journal={{Physical review letters}},
  volume={{91}},
  number={{10}},
  pages={{100402}},
  year={{2003}},
  publisher={APS}
}

@article{yarmchuk1979observation,
  title={{Observation of stationary vortex arrays in rotating superfluid helium}},
  author={{E. Yarmchuk, M. Gordon, and R. Packard}},
  journal={{Physical Review Letters}},
  volume={{43}},
  number={{3}},
  pages={{214}},
  year={{1979}},
  publisher={APS}
}

@article{tkachenko1966vortex,
  title={On vortex lattices},
  author={Tkachenko, VK},
  journal={Sov. Phys. JETP},
  volume={22},
  number={6},
  pages={1282--1286},
  year={1966}
}

@article{choi1998phenomenological,
  title={Phenomenological damping in trapped atomic Bose-Einstein condensates},
  author={Choi, S and Morgan, SA and Burnett, K},
  journal={Physical Review A},
  volume={57},
  number={5},
  pages={4057},
  year={1998},
  publisher={APS}
}

@article{patrick2023stability,
  title={Stability of quantized vortices in two-component condensates},
  author={Patrick, Sam and Gupta, Ansh and Gregory, Ruth and Barenghi, Carlo F},
  journal={Physical Review Research},
  volume={5},
  number={3},
  pages={033201},
  year={2023},
  publisher={APS}
}

@article{da2023vortex,
  title={Vortex generation in stirred binary Bose-Einstein condensates},
  author={Da Silva, Anac{\'e} N and Kumar, R Kishor and Bradley, Ashton S and Tomio, Lauro},
  journal={Physical Review A},
  volume={107},
  number={3},
  pages={033314},
  year={2023},
  publisher={APS}
}

@article{white2024triangular,
  title={Triangular vortex lattices and giant vortices in rotating bubble Bose-Einstein condensates},
  author={White, Angela C},
  journal={Physical Review A},
  volume={109},
  number={1},
  pages={013301},
  year={2024},
  publisher={APS}
}

@article{amette2022turbulence,
  title={Turbulence in rotating Bose-Einstein condensates},
  author={Amette Estrada, Julian and Brachet, Marc E and Mininni, Pablo D},
  journal={Physical Review A},
  volume={105},
  number={6},
  pages={063321},
  year={2022},
  publisher={APS}
}

@article{das2022vortex,
  title={Vortex formation and quantum turbulence with rotating paddle potentials in a two-dimensional binary Bose-Einstein condensate},
  author={Das, Subrata and Mukherjee, Koushik and Majumder, Sonjoy},
  journal={Physical Review A},
  volume={106},
  number={2},
  pages={023306},
  year={2022},
  publisher={APS}
}

@article{xing2023structure,
  title={Structure and dynamics of binary Bose--Einstein condensates with vortex phase imprinting},
  author={Xing, Jianchong and Bai, Wenkai and Xiong, Bo and Zheng, Jun-Hui and Yang, Tao},
  journal={Frontiers of Physics},
  volume={18},
  number={6},
  pages={62302},
  year={2023},
  publisher={Springer}
}

@article{ji2008dynamical,
  title={Dynamical creation of fractionalized vortices and vortex lattices},
  author={Ji, An-Chun and Liu, WM and Song, Jun Liang and Zhou, Fei},
  journal={Physical Review Letters},
  volume={101},
  number={1},
  pages={010402},
  year={2008},
  publisher={APS}
}

@article{bhat2023vortex,
  title={Vortex nucleation in rotating Bose-Einstein condensates with density-dependent gauge potential},
  author={Bhat, Ishfaq Ahmad and Mithun, Thudiyangal and Dey, Bishwajyoti},
  journal={Physical Review E},
  volume={107},
  number={4},
  pages={044210},
  year={2023},
  publisher={APS}
}

@article{edmonds2020vortex,
  title={Vortex patterns of atomic Bose-Einstein condensates in a density-dependent gauge potential},
  author={Edmonds, Matthew and Nitta, Muneto},
  journal={Physical Review A},
  volume={102},
  number={1},
  pages={011303},
  year={2020},
  publisher={APS}
}

@article{allen2014isotropic,
  title={Isotropic vortex tangles in trapped atomic Bose-Einstein condensates via laser stirring},
  author={Allen, AJ and Parker, NG and Proukakis, NP and Barenghi, CF},
  journal={Physical Review A},
  volume={89},
  number={2},
  pages={025602},
  year={2014},
  publisher={APS}
}

@article{bidasyuk2015stable,
  title={Stable Hopf solitons in rotating Bose-Einstein condensates},
  author={Bidasyuk, YM and Chumachenko, AV and Prikhodko, OO and Vilchinskii, SI and Weyrauch, M and Yakimenko, AI},
  journal={Physical Review A},
  volume={92},
  number={5},
  pages={053603},
  year={2015},
  publisher={APS}
}

@article{fetter2007lowest,
  title={Lowest-Landau-level description of a Bose-Einstein condensate in a rapidly rotating anisotropic trap},
  author={Fetter, Alexander L},
  journal={Physical Review A—Atomic, Molecular, and Optical Physics},
  volume={75},
  number={1},
  pages={013620},
  year={2007},
  publisher={APS}
}

@article{sanjay2025vortex,
  title={Vortex droplets and lattice patterns in two-dimensional traps: A photonic spin--orbit-coupling perspective},
  author={Sanjay, S and Veni, S Saravana and Malomed, Boris A},
  journal={Chaos, Solitons \& Fractals},
  volume={197},
  pages={116441},
  year={2025},
  publisher={Elsevier}
}

@article{biswal2026influence,
  title={Influence of helicoidal spin--orbit coupling and Rabi coupling in dynamics of 2D Bose--Einstein condensates},
  author={Biswal, Sai Satyaprakash and Veni, S Saravana},
  journal={The European Physical Journal Plus},
  volume={141},
  number={5},
  pages={593},
  year={2026},
  publisher={Springer}
}

@manual{comsol63,
  title        = {Vortex Lattice Formation in a Rotating
                  Bose--Einstein Condensate},
  organization = {COMSOL AB},
  address      = {Stockholm, Sweden},
  year         = {2025},
  note         = {COMSOL Multiphysics, version 6.3,
                  Semiconductor Module Application Library},
  url          = {https://www.comsol.com/model/vortex-lattice-formation-in-a-rotating-bose-einstein-condensate-14501}
}

\end{document}